\documentclass[11pt]{article}
\usepackage[a4paper,margin=2.3cm]{geometry}
\usepackage[T1]{fontenc}
\usepackage{mathptmx}
\usepackage[scaled=0.92]{helvet}
\usepackage{courier}
\usepackage{amsmath}
\usepackage{graphicx}
\usepackage[super,sort&compress]{natbib}
\usepackage{caption}
\usepackage{microtype}
\usepackage{lineno}
\usepackage{setspace}
\usepackage{needspace}
\usepackage{xurl}
\usepackage[hidelinks]{hyperref}
\hypersetup{pdftitle={The neutron shielding paradox},pdfauthor={Yasser Maghrbi}}
\DeclareCaptionLabelSeparator{bar}{\ \textbar\ }
\renewcommand{\figurename}{Fig.}

\setcitestyle{citesep={,}}
\newcommand{\sect}[1]{\par\medskip\Needspace{5\baselineskip}\noindent{\sffamily\bfseries\large #1}\par\smallskip}
\newcommand{\subsect}[1]{\par\medskip\Needspace{4\baselineskip}\noindent{\sffamily\bfseries #1}\par\smallskip}
\newcommand{\Hst}{\ensuremath{H^{*}}}
\newcommand{\Hten}{\ensuremath{H^{*}(10)}}
\begin{document}
\begin{flushleft}
{\sffamily\bfseries\LARGE The neutron shielding paradox\par}
\bigskip
{\sffamily\large Yasser Maghrbi$^{1,2,*}$\par}
\medskip
{\small $^{1}$Universit\'e C\^ote d'Azur, Observatoire de la C\^ote d'Azur, CNRS, Laboratoire ARTEMIS, 06300 Nice, France.\\
$^{2}$Center for Data Science, Artificial Intelligence, and Computational Research, Gulf University for Science and Technology, Kuwait.\\
$^{*}$e-mail: yasser.maghrbi@oca.eu\par}
\end{flushleft}
\bigskip
\noindent{\sffamily\bfseries
We show that a shield can remove nearly all thermal neutrons from an enclosure yet increase the radiation response inside it, which we call the neutron shielding paradox. For convex enclosures in a uniform isotropic thermal-neutron field, with geometrically thin walls that absorb neutrons without scattering and do not attenuate photons, a universal threshold applies: once the photon response per capture reaches four times that of the neutron removed, no size, shape or finite absorption depth restores protection. Below four, protection depends on where it is judged. In transport calculations with ICRP 74 coefficients, lining a spherical cavity with gadolinium lowers the ambient dose equivalent at its centre by 14\% but raises its volume average by 22\%, and theory predicts that removing three quarters of the lining leaves even the centre worse off than with no shield. Under the ambient dose proposed in ICRU Report~95 (ref.~\citenum{icru95}), every radiative absorber studied crosses the threshold. Capture $\gamma$-ray spectra measured at the MIT reactor in 1969 give the same result for five rare-earth elements, including two never simulated\cite{harper1969}. Reconstructing a published gadolinium dosimetry experiment\cite{klykov2001}, with conversion electrons included, gives an additional 126~keV deposited locally per capture, within the measured $140\pm30$~keV. Removing neutrons, protecting a point and protecting a space are different things.\par}
\bigskip

A missing neutron is not proof of protection. Thermal-neutron absorbers line spent-fuel casks and storage racks, the maze doors of medical accelerators, detector housings at neutron sources and the walls of irradiation rooms\cite{mccall1997,ncrp151,backis2022,wang2023}. They are compared by how well they remove neutrons: by absorption cross section, removal coefficient or transmission through a slab. These measures count neutrons; they say nothing about what capture leaves behind or about where in the shielded space protection is judged.

What capture leaves behind has been known almost as long as the neutron. In 1934 Lea saw $\gamma$ rays when neutrons crossed paraffin wax and attributed them to the radiative union of a neutron and a proton\cite{lea1934}; a year later Amaldi, Fermi and co-workers found that many nuclei capture slow neutrons with large probability\cite{fermi1935}. Reactor shielding has since treated capture $\gamma$ rays as a secondary source, often the dominant photon source behind thick shields, and the standard advice is to absorb thermal neutrons in $^{6}$Li or $^{10}$B, whose captures release their energy mainly as short-range ions\cite{rockwell1956,goldstein1959,chilton1984,shultis2000}. Gadolinium, the strongest thermal-neutron absorber among the natural elements, releases about 8~MeV per capture, almost all of it as $\gamma$ rays; that is why it tags neutrons in large water \v{C}erenkov detectors\cite{beacom2004,abe2022}. In shielding, the secondary photons are still handled material by material. Rare-earth composites are ranked by attenuation\cite{castley2019,banoqitah2022,lin2025}, a cross-system comparison shows that rare-earth content alone does not fix photon-shielding performance\cite{mezher2026}, and a study published in December 2026 finds that the order of boron and heavy-filler layers in planar polymer shields of equal mass changes the capture-$\gamma$ dose behind them by factors of 2 to 22, noting that the proposed ICRU 95 quantities could shift such ratios\cite{ozkalayci2026}. The same double role of shielding mass, as absorber and as source of secondaries, appears in space: around a charge-sensitive test mass, added spacecraft structure can either reduce or increase the stopping-proton population, depending on the phase of the solar cycle\cite{maghrbi2026sun}.

An enclosure poses the question differently. Every wall element is both a neutron sink and a photon source, and moving away from one wall brings an observer closer to another. A larger room places the walls further away but adds capturing area. Is there a size or shape that always restores protection, and is a space protected because its centre is? The tools to answer are old: escape probabilities written with exponential integrals\cite{case1953}, the chord geometry of convex bodies\cite{coleman1969,santalo1976} and the radiometry of integrating spheres\cite{jacquez1955}. We have not found them applied to capture spectra and to the quantities by which protection is judged.

Here we show that one ratio, fixed by the capture spectrum and the dose quantity, decides whether any ideal convex enclosure can protect the space inside it, and that its critical value is four. Below that value the answer depends on where protection is assessed: the centre of a shielded space and the space itself can receive opposite verdicts, and an incomplete shield can be worse than none. We call the gap between neutron removal and protection the neutron shielding paradox. Transport calculations in a sphere and a cube reproduce the theory, capture spectra measured more than fifty years ago and an energy-deposition experiment with gadolinium test the capture source, and the revision of operational dose quantities now under discussion\cite{icru95,otto2026} moves the absorbers across the threshold.

\begin{figure}[!tbp]
\centering
\includegraphics[width=\linewidth,height=0.60\textheight,keepaspectratio]{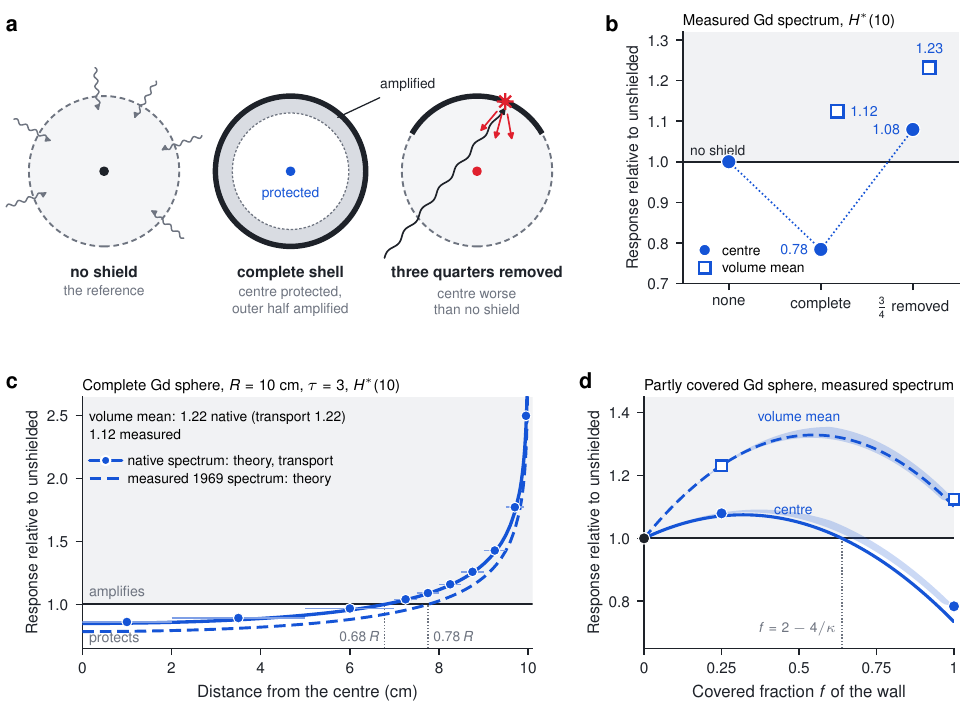}
\caption{\textbf{A shield can protect its centre without protecting the space it encloses.} \textbf{a} The same spherical cavity in an isotropic thermal-neutron field without a shield, with a complete gadolinium lining of normal optical thickness 3, and with three quarters of the lining removed (schematic). In the complete shell the shaded outer region is where the response exceeds the unshielded value (prediction for the measured spectrum); in the partial shell a neutron entering through the opening is captured on the remaining wall. \textbf{b} Central (circles) and volume-averaged (squares) response of the three states, predicted from the gadolinium capture spectrum measured in 1969 (ref.~\citenum{harper1969}) for \Hten\ with ICRP 74 coefficients; bars on the partial shell span the finite-depth bounds valid for any arrangement of the remaining wall. \textbf{c} Radial response of the complete sphere of radius 10~cm at $\tau=3$: transported shell averages for the native FLUKA capture source (points; horizontal bars, shell widths; vertical bars, standard errors from five cycles) and the exact ideal-sphere response for the native (solid) and measured (dashed) spectra, computed without fitted parameters. Dotted lines mark the predicted crossings of the unshielded value. \textbf{d} Central (solid) and volume-averaged (dashed) response of the partly covered sphere against the covered fraction of its wall, measured spectrum. Lines, opaque patches; bands, bounds at $\tau=3$ for any arrangement; the dotted line marks $f=2-4/\kappa$. Grey areas mark responses above the unshielded value. Source data are provided as a Source Data file.}
\label{fig:space}
\end{figure}

\subsect{A protected centre, an amplified space}
Consider a spherical cavity of 10~cm radius lined with natural gadolinium thick enough to absorb 95\% of normally incident thermal neutrons (normal optical thickness $\tau=3$), in an isotropic field of 25.3~meV neutrons (Fig.~\ref{fig:space}a). We transported this enclosure with FLUKA\cite{ahdida2022,battistoni2015}, including neutron scattering, finite wall thickness and photon transport, and scored the response in ten concentric shells relative to the same cavity without the lining (Methods). Judged by the conventional ambient dose equivalent \Hten\ with ICRP 74 coefficients\cite{icrp74}, the lining protects its centre: the central sphere of 2~cm radius receives 0.86 of the unshielded response. Averaged over the whole cavity, the same lining raises the response to 1.22 (Fig.~\ref{fig:space}c). In the transport, the first shell whose mean response exceeds the unshielded value lies between 7 and 7.5~cm from the centre; the ideal profile for the same capture source crosses at 6.8~cm, which places about 69\% of the enclosed volume above the unshielded value. Protection at the centre does not imply protection of the enclosed space.

What decides the outcome is one number, the capture response ratio
\begin{equation}
\kappa_q=\frac{\Gamma_q}{h_{n,q}},\qquad \Gamma_q=\int y_\gamma(E)\,h_{\gamma,q}(E)\,\mathrm{d}E,
\label{eq:kappa}
\end{equation}
which divides the response, in a quantity $q$, of the $\gamma$ rays emitted per capture by that of the incident neutron. It compares what a capture creates with what it removes, and depends on the capture spectrum and on the quantity, not on the wall. For an ideal sphere, with walls that absorb without scattering and photons that are not attenuated, the response at every radius follows from $\kappa_q$ and geometry alone (Methods). Without adjustable parameters, this exact expression reproduces the ten transported shells within 0.8\% (1.7\% in the outermost millimetre) and the whole-sphere mean within 0.2\% (Fig.~\ref{fig:space}c and Extended Data Fig.~1c). With the gadolinium capture spectrum measured in 1969 (ref.~\citenum{harper1969}) it predicts 0.78 at the centre and 1.12 over the volume, with amplification beyond 0.78 of the radius, about half the volume; the conversion-aware FIFRELIN cascade\cite{almazan2023,litaize2015} gives the same picture. The amplified fraction depends on the source: a uniform 15\% change of the measured photon response moves it between 31 and 80\% (Extended Data Fig.~2b); at the lower end the volume average falls to 0.96, yet the outer 31\% of the volume is still amplified while the centre is protected. In a sphere the two verdicts have separate thresholds: the volume average is amplified once $\kappa$ exceeds 8/3 for an opaque wall (2.61 at $\tau=3$), but the centre only once $\kappa$ exceeds four (3.80). Taken at their nominal values, the spectra measured in 1969 for neodymium, samarium, gadolinium and erbium fall between the two, with central responses of 0.72--0.81 and volume means of 1.03--1.17 (Supplementary Table~2). These volume-average excesses do not survive a 15\% reduction of the photon response, the uncertainty of the spectra, whereas the central protection holds for every element across that range. Spherical symmetry also makes the central and volume-averaged responses of a complete lining independent of the angular distribution of the incident neutrons, so they hold in a broad uniform beam as well as in an isotropic field (Methods).

\subsect{Less shield, more radiation}
The sphere also predicts what happens when part of a shield is missing. Cover a fraction $f$ of its wall with patches that are opaque to neutrons and transparent to photons. Neutrons that pass through the gaps cross the cavity, and because chords entering a sphere with a cosine distribution end uniformly over its surface\cite{jacquez1955}, a fraction $f$ of them is captured on the far side. The response at the centre is then
\begin{equation}
F(f)=1-f+\frac{\kappa}{4}\,f(2-f)
\label{eq:coverage}
\end{equation}
for any arrangement of the patches. For $2<\kappa<4$ the complete shell protects its centre, yet every coverage below $f=2-4/\kappa$ amplifies (Fig.~\ref{fig:space}d), and gadolinium under \Hten\ lies in this window. At $\tau=3$, where Eq.~(\ref{eq:coverage}) becomes a pair of bounds valid for any arrangement (Methods), the theory predicts three states under one unchanged quantity (Fig.~\ref{fig:space}b). Without a shield the response is 1, and with the complete shell and the measured spectrum it is 0.78 at the centre; with three quarters of the shell removed it rises to 1.08 at the centre and 1.23 over the volume, so the partial shell is worse than no shield. The missing part of a neutron shield can feed the part that remains. In the opaque limit, three of every seven captures in the quarter-covered sphere are made by neutrons that entered through the openings and crossed the cavity to the remaining wall. The reversal at the centre survives a uniform 15\% change of the measured photon response and either treatment of its energy normalization (Extended Data Fig.~2a). Averaged over the volume, a partial covering never does better than in proportion to its coverage, so if the complete sphere amplifies on average, so does every partial one (Supplementary Note~3).

\begin{figure}[!tbp]
\centering
\includegraphics[width=\linewidth,height=0.62\textheight,keepaspectratio]{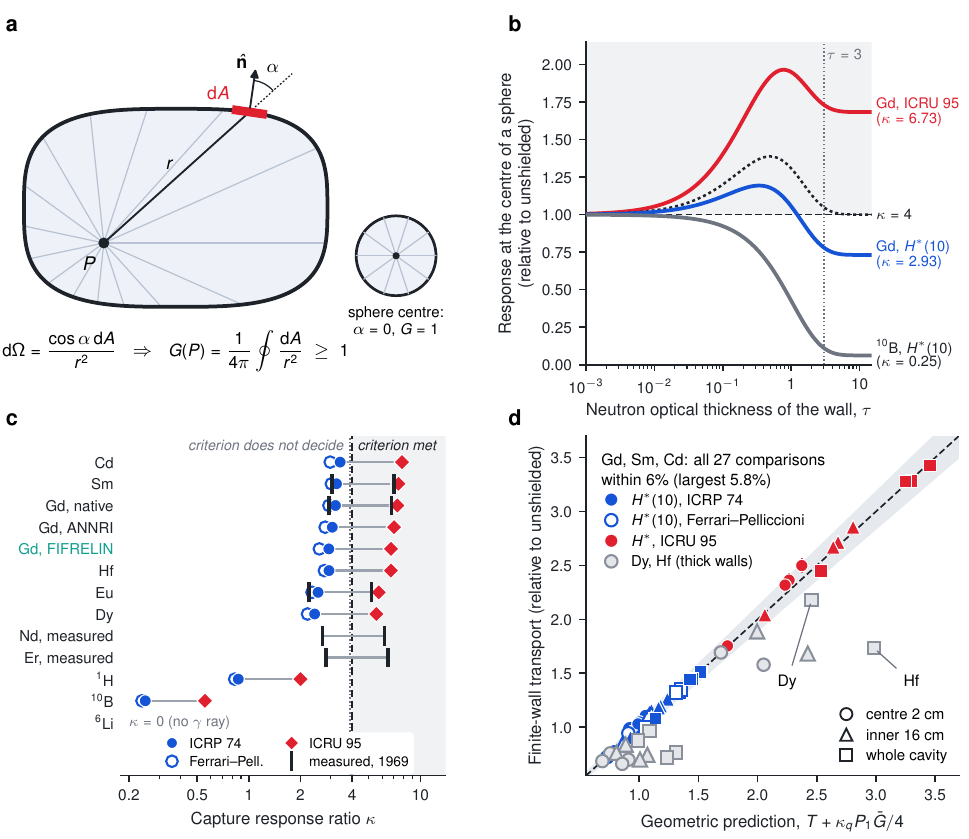}
\caption{\textbf{A threshold of four, independent of enclosure size and shape.} \textbf{a} An interior point $P$ sees a wall element $\mathrm{d}A$ at distance $r$ under the solid angle $\mathrm{d}\Omega=\cos\alpha\,\mathrm{d}A/r^{2}$. Because an area is never smaller than its projection, $G(P)\ge1$ at every interior point of a closed convex surface; equality holds only at the centre of a sphere (right). \textbf{b} Exact response at the centre of an ideal spherical enclosure, Eq.~(\ref{eq:sphere}), against the optical thickness of its wall, for $\kappa=6.73$ (gadolinium, FIFRELIN source, ICRU 95), 4 (dotted), 2.93 (gadolinium, FIFRELIN source, \Hten\ with ICRP 74 coefficients) and 0.25 ($^{10}$B, \Hten). The $\kappa=4$ curve returns to unity for thick walls, which makes four the sharpest threshold valid for every wall thickness. \textbf{c} Capture response ratios of the six radiative absorbers (native capture spectra), the ANNRI-Gd and FIFRELIN gadolinium sources and single-line references for $^{1}$H and $^{10}$B, for ICRP 74 (filled circles) and Ferrari--Pelliccioni (open circles) coefficients of \Hten\ and for ICRU 95 coefficients (diamonds). The dashed line marks $\kappa=4$ and the dotted line the threshold of 3.87 at $\tau=3$; in the grey area the all-point criterion is met. Black ticks mark $\kappa$ for ICRP 74 and ICRU 95 from capture spectra measured in 1969 (ref.~\citenum{harper1969}); the neodymium and erbium rows, outside the transport campaign, show these measured values only. \textbf{d} Response predicted from geometry and the capture spectrum alone, $T+\kappa_qP_1\bar G/4$, against finite-wall transport for the cube of Fig.~\ref{fig:paradox}, for six absorbers, three scoring regions (marker shape) and three coefficient sets (colours and fills as in \textbf{c}); dysprosium and hafnium in grey. The dashed line is equality and the band marks differences of up to 6\%. Sampling errors in \textbf{c} are smaller than the symbols. Source data are provided as a Source Data file.}
\label{fig:threshold}
\end{figure}

\subsect{The number four}
Why should a wall that captures 98\% of the neutrons reaching it leave most of the space worse off, and would a larger or differently shaped enclosure help? The answer rests on two properties of isotropic radiation (Fig.~\ref{fig:threshold}a). First, a uniform isotropic field of scalar fluence $\Phi_0$ delivers to any surface an inward current of only $\Phi_0/4$ per unit area. A thick wall removes all the neutrons that would have reached a point behind it, but captures, per unit area, only a quarter of that fluence. Second, a wall element $\mathrm{d}A$ at distance $r$, whose normal makes an angle $\alpha$ with the line of sight, subtends $\cos\alpha\,\mathrm{d}A/r^{2}$. Because an area is never smaller than its projection, a closed convex wall that emits isotropically per unit area delivers to every interior point at least as much as a spherical wall delivers to its centre. As the enclosure grows, each element of wall contributes less, in proportion to the inverse square of its distance, but the emitting area grows in the same proportion, so the capture radiation is not diluted. Within the ideal model, a larger room is no refuge.

For a closed convex enclosure with a thin wall of normal optical thickness $\tau$ that absorbs without scattering, in a uniform isotropic thermal field, with capture $\gamma$ rays emitted isotropically and not attenuated, the response at any interior point $P$ relative to its unshielded value obeys
\begin{equation}
F_q(P)\;\ge\;1+\left[\frac{\kappa_q P_1(\tau)}{4}-\bigl(1-e^{-\tau}\bigr)\right]G(P),
\label{eq:bound}
\end{equation}
where $P_1(\tau)=1-2E_3(\tau)$ is the probability that a neutron reaching the wall is captured on its first crossing\cite{case1953}, $E_3$ is the third exponential integral, and $G(P)=(1/4\pi)\oint\mathrm{d}A/r^{2}\ge1$ is a geometric multiplier (Methods). The first term in the bracket is the photon gain; the second bounds the neutron loss. Because $G\ge1$, the response exceeds its unshielded value at every interior point once $\kappa_q>4(1-e^{-\tau})/P_1(\tau)$, a threshold of 3.87 at $\tau=3$ that approaches four for thick walls (Extended Data Fig.~3b). A source with $\kappa\ge4$ therefore raises the response everywhere inside any such enclosure, whatever its size, shape or finite absorption depth.

No smaller number has this property, because at the centre of an ideal sphere, the one point where $G=1$, the response is exactly
\begin{equation}
F(\tau)=e^{-\tau}+\frac{\kappa}{4}\bigl[1-2E_3(2\tau)\bigr],
\label{eq:sphere}
\end{equation}
which tends to $\kappa/4$ for an opaque wall (Fig.~\ref{fig:threshold}b). Any $\kappa$ below four eventually protects the centre of a thick sphere, and $\kappa=4$ returns it exactly to the unshielded value. For $1<\kappa<4$ the central response first rises with wall thickness and then falls, as simulations of gadolinium-loaded polymer slabs have also found\cite{banoqitah2022,patent2021}. The number four has a plain meaning: a thick wall takes away every neutron that would have reached a point, the field delivers only a quarter of its fluence to the wall, and so a capture must be worth four neutrons to give back what the wall removes. Expressed as a photon response per capture, four corresponds to 42.4~pSv~cm$^{2}$ for \Hten\ and 16.0~pSv~cm$^{2}$ for \Hst.

The geometry is that of an integrating sphere turned inside out. A Lambertian wall fills any convex cavity with a uniform field, which is why integrating spheres work\cite{jacquez1955}. An isotropic emitter is instead brightest towards grazing directions, so its field is weakest where the walls are seen face-on and grows towards them. The centre of a sphere is where the geometric multiplier takes its smallest possible value, which is why a central reading is the most favourable one a space can offer.

\begin{figure}[!tbp]
\centering
\includegraphics[width=\linewidth,height=0.60\textheight,keepaspectratio]{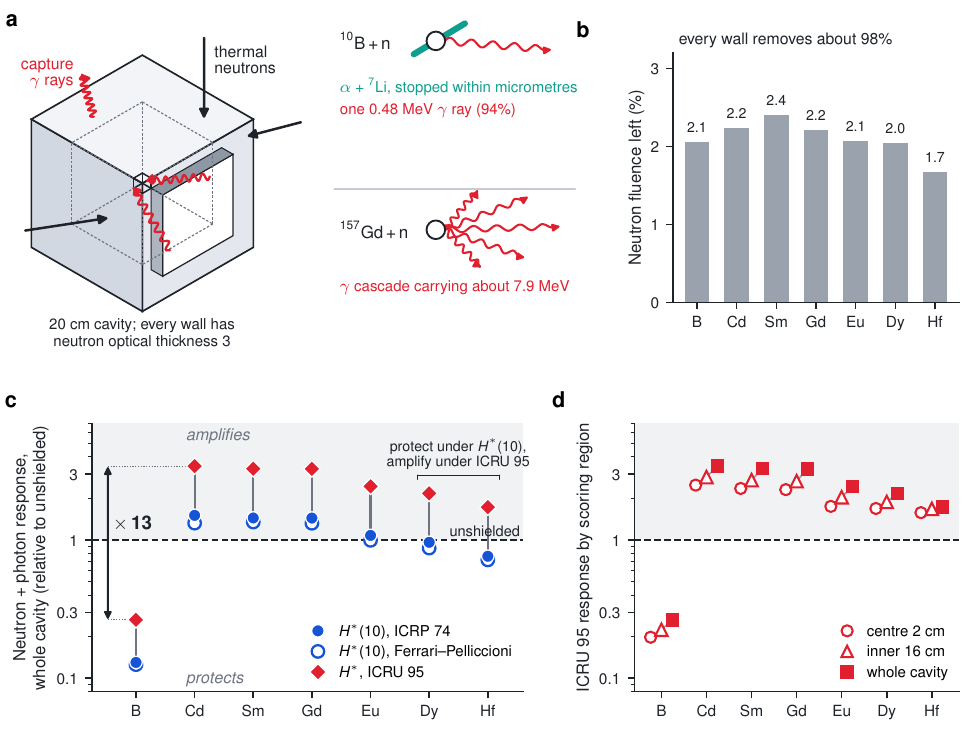}
\caption{\textbf{Equal neutron removal, a thirteenfold spread in radiation.} \textbf{a} A 20~cm cubic air cavity in an isotropic 25.3~meV neutron field, enclosed by complete walls of normal absorption optical thickness 3 (schematic; wall thickness exaggerated; dashed, inner 16~cm scoring cube; solid, central 2~cm cube). Right, capture in $^{10}$B releases its energy mainly as $\alpha$ and $^{7}$Li ions of micrometre range, with one 0.48~MeV $\gamma$ ray in 94\% of captures; capture in $^{157}$Gd releases about 7.9~MeV as a cascade of $\gamma$ rays. \textbf{b} Neutron scalar fluence left in the whole cavity, relative to the unshielded cavity. \textbf{c} Whole-cavity neutron-plus-photon response relative to the unshielded cavity, for the ambient dose equivalent \Hten\ with ICRP 74 coefficients (filled circles) and Ferrari--Pelliccioni coefficients (open circles), and for the ambient dose \Hst\ with ICRU 95 coefficients (diamonds). Vertical lines join the three evaluations of the same transported field; the grey area marks responses above the unshielded value. \textbf{d} ICRU 95 response of each absorber in the central 2~cm cube (circles), the inner 16~cm cube (triangles) and the whole cavity (filled squares). Values are means of five independent transport cycles; error bars are standard errors, including the uncertainty of the unshielded reference, and are smaller than the symbols in \textbf{c}. Source data are provided as a Source Data file.}
\label{fig:paradox}
\end{figure}

\subsect{Seven walls, one ratio}
The sphere shows the role of geometry; a comparison of materials shows the role of the capture spectrum. We placed seven natural elements (boron, gadolinium, samarium, cadmium, europium, dysprosium and hafnium) as complete walls of the same normal optical thickness, $\tau=3$, around a cubic air cavity of 20~cm side, from 20~$\mu$m of gadolinium to 6.4~mm of hafnium (Fig.~\ref{fig:paradox}a). All seven leave 1.7--2.4\% of the unshielded neutron fluence in the cavity (Fig.~\ref{fig:paradox}b). Although the seven walls remove neutrons almost equally well, the radiation they leave behind differs widely (Fig.~\ref{fig:paradox}c). Under the ambient dose \Hst\ proposed in ICRU Report~95 (ref.~\citenum{icru95}) the whole-cavity response is 0.265 behind boron and 3.43 behind cadmium, a factor of 13 apart; under \Hten\ the cadmium-to-boron ratio is 11.6 with ICRP 74 coefficients and 10.6 with the Ferrari--Pelliccioni coefficients built into FLUKA\cite{ferrari1994}. Gadolinium, samarium and cadmium raise the whole-cavity response under every coefficient set, and behind each radiative absorber capture $\gamma$ rays carry more than 97\% of what remains.

The thirteenfold spread is largely explained by the capture response ratio. Averaging the first-encounter terms of Eq.~(\ref{eq:bound}) over a scoring volume gives the estimate $F_q^{(1)}=T+\kappa_qP_1\bar G/4$, in which the uncollided transmission $T$ and the averaged multiplier $\bar G$ come from geometry alone (Methods). For gadolinium, samarium and cadmium this estimate reproduces all 27 combinations of scoring region and coefficient set within 6\% of the transport values (Fig.~\ref{fig:threshold}d); the comparisons share transported fields and capture spectra, so they test the separation of source and geometry rather than providing independent checks. The thicker dysprosium and hafnium walls fall below the estimate as they absorb part of their own photons, which lies outside the conditions of the bound rather than against it.

Where do real absorbers fall? The capture spectra recorded in the transport give $\kappa_{74}=2.42$--3.40 with ICRP 74 coefficients, below 3.87, and $\kappa_{95}=5.53$--7.80 with ICRU 95 coefficients, above four (Fig.~\ref{fig:threshold}c). A thermal neutron counts 2.64 times less under \Hst\ than under \Hten, whereas a $\gamma$ ray between 0.1 and 10~MeV counts only 11--17\% less, so $\kappa_{95}/\kappa_{74}$ lies between 2.20 and 2.35 for any such spectrum (Supplementary Note~4). Hydrogen and boron capture stay below the threshold under both quantities, and $^{6}$Li capture emits no $\gamma$ ray. The classification does not need a transport code. In 1969 Harper, working with Rasmussen at the MIT reactor, recorded the thermal-capture $\gamma$-ray spectra of natural neodymium, samarium, europium, gadolinium and erbium with Ge(Li) pair and Compton-suppression spectrometers, including the unresolved continuum\cite{harper1969}. His spectra give $\kappa_{74}=2.69$, 3.06, 2.25, 2.94 and 2.82 and $\kappa_{95}=6.16$, 7.01, 5.19, 6.76 and 6.49. Every element falls on the predicted side under both quantities, more than 20\% from the threshold and beyond the 15\% relative uncertainty that Harper estimated for his intensities. Neodymium and erbium were never part of the transport campaign; the criterion classifies them from measured nuclear data alone. Undoing Harper's normalization to the capture binding energy leaves every $\kappa_{95}$ above four (4.47--7.28). For samarium, europium and gadolinium the measured values lie 6--11\% below the native FLUKA values, a difference that depends partly on that normalization, and for gadolinium the measured spectrum agrees within 0.5\% with the FIFRELIN cascade for all three coefficient sets (Methods).

\subsect{Same field, opposite verdict}
The quantity used to judge protection enters twice, through the neutrons a wall removes and through the photons it creates. For two of the seven walls it decides the sign. Dysprosium and hafnium lower the whole-cavity response under \Hten, to 0.96 and 0.76 with ICRP 74 coefficients, but raise it under \Hst, to 2.18 and 1.73 (Fig.~\ref{fig:paradox}c). Only the weights given to the transported neutrons and photons differ between the two evaluations. The radiation field is unchanged; the verdict on protection is reversed. The reversal concerns the effectiveness of a shield, not the size of a dose: for gadolinium the absolute whole-cavity response is 14\% lower under \Hst\ than under \Hten, yet its ratio to the unshielded cavity rises from 1.44 to 3.28, because the unshielded reference, a pure neutron field, falls by a factor of 2.64 while the capture photons lose only about 15\%.

The amplification persists when the field is evaluated with the ICRP 116 coefficients for effective dose in isotropic irradiation\cite{icrp116}, used as fluence weights: the six radiative walls give whole-cavity responses of 3.0 (hafnium) to 6.2 (cadmium), boron gives 0.38, and every capture spectrum examined has $\kappa$ between 9.7 and 14.1 (Extended Data Fig.~4). The difference from \Hten\ lies mainly in the neutron weight, 10.6~pSv~cm$^{2}$ at thermal energy against 1.76~pSv~cm$^{2}$ for effective dose in this geometry.

These results are relevant to the current discussion of the new quantities. ICRU Report~95, prepared with ICRP, recommends replacing \Hten\ by \Hst\ for area monitoring\cite{icru95,icrp116}. A review published in November 2026 surveys the open issues after five years and concludes that the differences expected in typical workplace fields would not by themselves justify changing shielding or other optimization measures\cite{otto2026}, and in September 2026 nine nuclear industry and medical associations questioned the case for implementing the new quantities across the wider nuclear industry\cite{wna2026}. Discussion has concentrated on instruments, calibration and recorded doses\cite{eurados2022,gilvin2023,otto2026}. Absorbing enclosures in thermal-neutron fields are a case where the change of quantity alters not only the reading but the sign of a shield's assessed benefit.

\begin{figure}[!tbp]
\centering
\includegraphics[width=\linewidth,height=0.58\textheight,keepaspectratio]{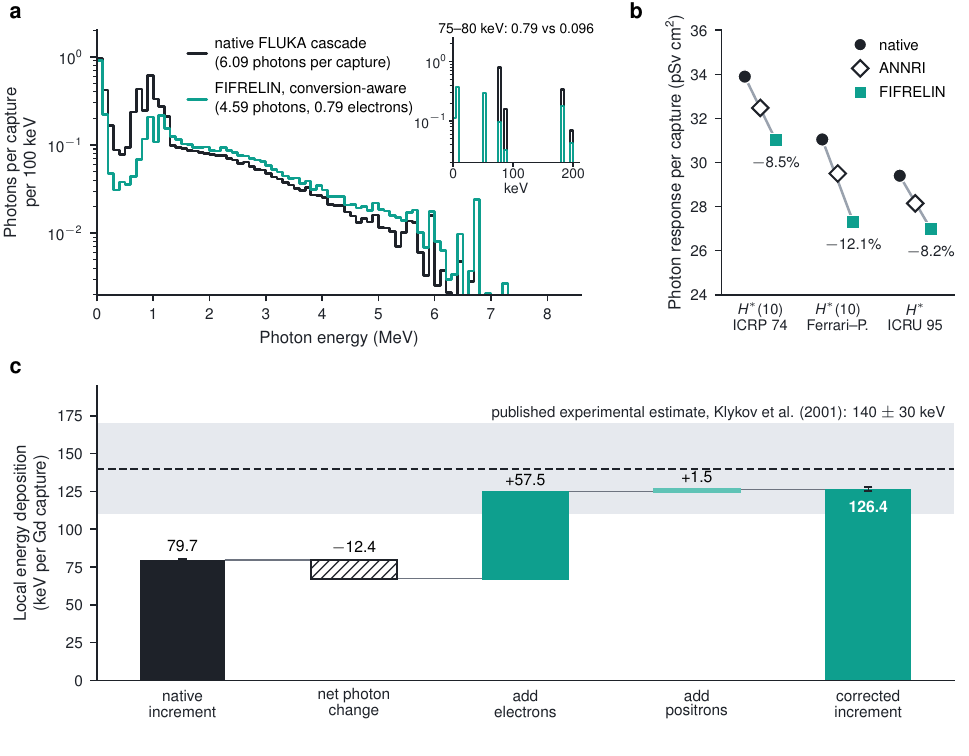}
\caption{\textbf{Correcting the capture source raises local deposition and lowers the distant photon field.} \textbf{a} Photon spectra per natural-gadolinium capture from the native FLUKA inventory and from 106,144 sampled FIFRELIN cascades, in 100~keV bins; legend values are photons and electrons per capture. Inset, 0--210~keV in 5~keV bins: the 75--80~keV bin containing the 79.5~keV transition of $^{158}$Gd holds 0.79 native and 0.096 FIFRELIN photons per capture. \textbf{b} Photon response per capture for the three coefficient sets from the native source, the ANNRI-Gd model (open diamonds; photons only) and FIFRELIN; percentages give the FIFRELIN change relative to native. \textbf{c} Energy deposited in the gadolinium-loaded Fricke solution per gadolinium capture in the reconstructed experiment of Klykov et al.\cite{klykov2001}: native increment, net photon change (FIFRELIN minus native photons; hatched), electron and positron contributions of the FIFRELIN cascade, and corrected increment. The grey band is the published experimental estimate, $140\pm30$~keV; error bars are Monte Carlo standard errors from five independent blocks. Source data are provided as a Source Data file.}
\label{fig:source}
\end{figure}

\subsect{Testing the capture source}
Whether a capture model is right can depend on where one looks. The native FLUKA cascade of gadolinium emits only photons, 6.09 per capture, whereas FIFRELIN, which follows the statistical approach of DICEBOX\cite{becvar1998}, emits 3.81 nuclear $\gamma$ rays, 0.78 atomic photons and 0.79 electrons (Fig.~\ref{fig:source}a). Both close the capture energy, so the energy balance used to verify capture sources in transport codes\cite{ozkalayci2026} cannot tell them apart. The clearest difference is the strongly converted 79.5~keV transition of $^{158}$Gd\cite{kibedi2008,pomme2023}. Klykov and colleagues compared ferrous sulphate (Fricke) dosimeters with and without gadolinium in a reactor neutron beam and reported that each gadolinium capture deposits an additional $140\pm30$~keV locally\cite{klykov2001}. Our reconstruction of their experiment gives an increment of $79.7\pm0.6$~keV per capture with the native cascade. Replacing the native secondaries at the recorded capture positions with FIFRELIN cascades raises this to $126.4\pm1.4$~keV, within the measured interval (Fig.~\ref{fig:source}c), while the same correction lowers the photon response per capture by 8--12\% (Fig.~\ref{fig:source}b and Extended Data Fig.~5). Correcting the capture source raises the energy deposited near the capture and lowers the photon field available far from it, so agreement with one observable does not justify rescaling a capture source uniformly. The reconstruction carries systematic uncertainties beyond these sampling errors, including a modelled loaded-to-blank neutron fluence ratio of 0.64 against about 0.75 implied by the published data (Methods). All four gadolinium sources, native, two cascade models and the 1969 measurement, lie below the threshold under \Hten\ and above four under \Hst.

\subsect{Three questions, one criterion}
Removing neutrons, protecting a point and protecting a space are three questions that are usually answered together. The results separate them and tie them to one number that can be computed from a capture spectrum before an enclosure is chosen. If the photon response per capture reaches four times that of the neutron, or 42.4~pSv~cm$^{2}$ for \Hten\ and 16.0~pSv~cm$^{2}$ for \Hst, no enlargement, reshaping, thickening or opening of an ideal convex enclosure restores protection anywhere inside it. Below four, the answer depends on where it is sought: a central reading can report protection while much of the space is amplified, and a partial shield can be worse than none. A remedy must change the wall itself: a capture channel without hard photons, such as $^{6}$Li or $^{10}$B, or a photon-attenuating layer inside the absorber. Shielding practice has long paired absorbers with photon shields\cite{chilton1984,shultis2000,ncrp151}; the criterion states when the pairing is necessary rather than prudent, and the proposed quantity asks much more of the photon shield. To return the whole cube to its unshielded response, a photon liner behind gadolinium, samarium or cadmium must remove about a third of their capture-photon response under \Hten\ but about 70\% under \Hst\ (Methods). The criterion is sufficient, not necessary: gadolinium, samarium and cadmium lie below it under \Hten\ and still raise the response averaged over the space.

The results describe an operational quantity in an empty cavity, not the dose to a person, and they rest on stated idealizations: convex enclosures, isotropic thermal fields and absorption-only walls. The classification does not depend on the single energy of 25.3~meV: in a 293~K Maxwellian field with $1/v$ absorption the critical photon responses become 41.9 and 16.4~pSv~cm$^{2}$, every native and measured spectrum still lies between them, and the centre of an ideal complete sphere still protects under \Hten\ (0.64--0.91) and amplifies under \Hst\ (1.29--1.87). For cadmium, dysprosium and hafnium the classification rests on calculated spectra; line-and-continuum yields measured for 75 elements in 1970\cite{ga1970} could test them. The geometry itself can be measured: a hollow sphere of 10~cm radius lined with 25~$\mu$m of gadolinium, in a broad uniform thermal beam, would test both the central protection and the volume-averaged amplification (Methods).

Where absorber linings surround occupied or sensitive spaces in thermal-neutron fields, such as irradiation rooms, beamline enclosures and detector housings, a measurement at one point does not establish that the space is protected, and the photon contribution rather than neutron removal decides whether a lining helps. The distinction between an integrated quantity and its spatial distribution also arises in large liquid-argon detectors, where nuclear data that change the total neutron-capture yield by only about 2\% change the fiducial fraction of calibration captures by 9--13\%\cite{maghrbi2026argon}. Reporting the neutron and photon contributions separately, with the quantity, the coefficient set and the region over which the response is averaged, would let a shielding verdict be re-evaluated for any quantity and any part of the space without new transport calculations. Neutron absorbers are chosen for what they remove. Protection depends on what they create.

\sect{Methods}
\subsect{Transport model and material matching}
Calculations used FLUKA version 4-5.2 with the PRECISIO defaults and the pointwise JEFF-3.3 neutron library\cite{ahdida2022,battistoni2015,ferrari2005,plompen2020}. Elemental compositions were natural. The absorption depth was matched from the tabulated 2,200~m~s$^{-1}$ absorption cross sections\cite{sears1992,nist}, 767, 49,700, 5,922, 2,520, 4,530, 994 and 104.1~b for B, Gd, Sm, Cd, Eu, Dy and Hf, and from standard atomic weights and densities\cite{crc2016} of 2.34, 7.90, 7.52, 8.69, 5.24, 8.55 and 13.31~g~cm$^{-3}$. The resulting thicknesses (Supplementary Table~5) give $\tau=3$ at the tabulated cross section; library cross sections and scattering were transported as they are, so the matched depth is nominal. The cavity occupied the cube $-10<x,y,z<10$~cm and a concentric outer cube defined the absorber. Air filled the exterior to a radius of 19.8~cm, beyond which a FLUKA FLOOD source of radius 20~cm generated an isotropic inward field; all cases, including the 6.4~mm hafnium wall, used the same source and reference geometry. The production campaign comprised the seven absorbers and air and vacuum controls, each in five independently seeded cycles of 150,000 primary neutrons (6.75 million histories). An earlier campaign with boron and gadolinium walls, a source sphere of radius 18~cm and 6 million histories gave the same boron--gadolinium contrast. Separate runs served for the monoenergetic coefficient checks (420,000 photon histories), the Klykov reconstruction (4.5 million neutron histories) and the cascade replay (4 million particle histories). Electron and photon transport cut-offs were 10 and 5~keV; electrons were not scored in the cube campaign, so the response is the neutron-plus-photon response throughout.

\subsect{Scoring and response quantities}
Track-length neutron and photon spectra were scored in three non-overlapping regions, the central 2~cm cube (8~cm$^{3}$), the rest of the concentric 16~cm cube (4,088~cm$^{3}$) and the rest of the cavity (3,904~cm$^{3}$), and combined with volume weights to give averages over the nested cubes of 8, 4,096 and 8,000~cm$^{3}$ used in the figures. Neutron spectra used 400 logarithmic bins and photon spectra 1,999 linear bins of 5~keV from 5~keV to 10~MeV. The scores were folded with three coefficient sets: the tabulated ICRP 74 values for \Hten\cite{icrp74,icru57}, the Ferrari--Pelliccioni values for \Hten\cite{ferrari1994,pelliccioni2000} and the ICRU 95 values for \Hst\cite{icru95}, with log--log interpolation. Photon contributions below the tabulated minimum were set to zero and neutron coefficients were held constant below theirs, which affects less than $2\times10^{-5}$ of the neutron response. At 25.3~meV the neutron coefficients are 10.6~pSv~cm$^{2}$ for \Hten\ and 4.009~pSv~cm$^{2}$ for \Hst. The response of a region is the sum of its neutron and photon folds divided by the same sum in the matched air case; the neutron quantity in Fig.~\ref{fig:paradox}b is the ratio of scalar fluences. The order of the seven absorbers is the same in every scoring region and coefficient set, except that samarium and cadmium exchange places with Ferrari--Pelliccioni coefficients. FLUKA's internal \Hten\ photon coefficients follow Ferrari and Pelliccioni and lie 20--58\% below the ICRP 74 table between 4 and 8~MeV (Extended Data Fig.~6; monoenergetic checks in the Source Data), enough to move the ideal whole-sphere response of the FIFRELIN gadolinium source from 1.12 to 0.99; all folds were therefore made explicitly from the declared tables.

\subsect{Capture-source inventories}
A user routine recorded the target isotope, statistical weight and emitted particles of every capture. The six radiative-absorber cases contained 2,181,447 recorded captures and 12,723,946 photons; all prompt secondaries were photons. $\Gamma_q$ was computed from the individual photon energies and divided by the summed capture weights, keeping the contributions of rare isotopes. Sampling uncertainties of $\kappa$, from a delete-one jackknife over the five cycles, are below 0.05\%. For $^{10}$B and $^{1}$H capture, $\kappa$ was computed from single lines, 0.4776~MeV with a yield of 0.94 and 2.2246~MeV with a yield of 1\cite{choi2007}; the dominant $^{6}$Li(n,$\alpha$)t reaction emits no $\gamma$ ray. Native spectra are shown in Extended Data Fig.~7.

\subsect{Geometric bound}
A wall element of area $\mathrm{d}A$ receives the inward current $\Phi_0/4$ with a cosine angular distribution and captures a fraction $P_1(\tau)=1-2E_3(\tau)$ of it on first crossing\cite{case1953}. Seen from an interior point $P$ at distance $r$, with $\mu=\cos\alpha$, it subtends $\mathrm{d}\Omega=\mu\,\mathrm{d}A/r^{2}$, so its isotropically emitted capture photons give a response $(\Phi_0P_1/4)\,\Gamma_q\,\mathrm{d}\Omega/(4\pi\mu)$. The unshielded neutron response arriving from the same solid angle is $\Phi_0h_{n,q}\,\mathrm{d}\Omega/4\pi$, of which the wall removes the fraction $1-e^{-\tau/\mu}\le(1-e^{-\tau})/\mu$, since $1-e^{-\tau x}$ is concave in $x=1/\mu\ge1$. Per direction, the net change relative to the unshielded response is therefore at least $[\kappa_qP_1/4-(1-e^{-\tau})]\,\mathrm{d}\Omega/(4\pi\mu)$, and integrating over directions gives Eq.~(\ref{eq:bound}) with $G(P)=(1/4\pi)\oint\mathrm{d}\Omega/\mu=(1/4\pi)\oint\mathrm{d}A/r^{2}$. Photons from later captures only add and are omitted. Because $P_1(\tau)>1-e^{-\tau}$ for every finite positive $\tau$, the threshold $\kappa^{*}(\tau)=4(1-e^{-\tau})/P_1(\tau)$ is below four, and $\kappa\ge4$ amplifies strictly at every interior point. In the opaque limit $\kappa^{*}\to4$, and a source with $\kappa=4$ gives exactly the unshielded response at the centre of a sphere. The argument holds direction by direction, so it also applies to walls of varying depth (each element compared with its own $\kappa^{*}$) and to enclosures with openings, through which a direction contributes neither loss nor gain; every patch of a convex surface still receives the undisturbed external current. A neutron that crosses one wall uncaptured reaches another with at most $e^{-\tau}$ of the incident radiance, so later captures add at most 5\% to the photon response at $\tau=3$ (Supplementary Note~1).

\subsect{Scoring-volume estimate}
For a scoring volume, $\bar G$ and the uncollided transmission $T$ were averaged over uniformly distributed points: $\bar G=1.224$, 1.453 and 1.793 and $T=0.0281$, 0.0234 and 0.0209 for the central cube, the inner cube and the whole cavity. Face symmetry and convolution reduced $\bar G$ to two-dimensional integrals evaluated by adaptive quadrature, and an independent point-grid quadrature reproduced the averages (Supplementary Note~4 and Extended Data Fig.~1a); for a sphere the average is exactly 3/2. $T$ averages $\exp(-\tau/\mu)$ over isotropic directions, with $\mu$ the direction cosine on the entry face and the entry-face probabilities integrated exactly. Neither calculation uses a receiver tally; transport enters the estimate only through the native capture spectrum in $\kappa_q$. The analytic neutron term for the whole cavity, 0.0209, compares with scored scalar-fluence ratios of 0.017--0.024. For Extended Data Fig.~1b the transported photon response was divided by $\kappa_qP_1\bar G/4$, normalized to the incident fluence of the ideal field rather than to the matched air run; the two normalizations differ by less than 0.4\%. The ratio combines photon self-absorption, neutron scattering and finite-wall geometry and is not a pure escape probability.

\subsect{Protection on average}
With the first-encounter estimate and the two-encounter bracket, the ideal whole cube at $\tau=3$ is protected on average if $\kappa<2.118$ and amplified on average if $\kappa>2.224$; both are sufficient conditions, and between them the bracket does not decide. Hydrogen and boron capture lie below 2.118 under both quantities. The six radiative absorbers lie above 2.224 under ICRU 95 and under \Hten\ with ICRP 74 coefficients; with Ferrari--Pelliccioni coefficients dysprosium ($\kappa=2.20$) lies in between. For dysprosium and hafnium the first-encounter estimate with ICRP 74 coefficients is above unity (1.09 and 1.31) while the transported values are 0.96 and 0.76: their thicker walls absorb part of their own photons, and these calculations do not separate that effect from scattering and finite-wall geometry. Their protective verdict under \Hten\ therefore comes from the finite wall, not from the capture spectrum alone. The volume-averaged response exceeds the central value by 10--41\% for the radiative absorbers.

\subsect{Spherical enclosure}
A spherical cavity of radius 10~cm was lined with natural gadolinium of normal optical depth 3 at the tabulated cross section, with matched air and vacuum controls. An inward isotropic source on a concentric sphere of radius 10.1~cm produced the same 25.3~meV field; the vacuum control reproduces the expected fluence in every shell to within 0.3\%. Neutron and photon track-length spectra were scored in ten concentric shells with boundaries at 2, 5, 7, 7.5, 8, 8.5, 9, 9.5 and 9.9~cm, in five independently seeded cycles, and folded as in the cube. For the ideal sphere, the response at distance $\rho$ from the centre is $T(\rho)+(\kappa_q/4)[1-2E_3(2\tau)]G(\rho)$ with $G(\rho)=(R/2\rho)\ln[(R+\rho)/(R-\rho)]$, because both crossings of a chord share the same incidence cosine and the captures remain uniform over the wall. $T(\rho)$ is the mean of $\exp(-\tau/\mu)$ over isotropic directions, with $\mu=[1-(\rho\sin\psi/R)^2]^{1/2}$ for a direction at angle $\psi$ to the radius; both terms were averaged over each shell by adaptive quadrature, and $\kappa_q$ was taken from the native gadolinium spectrum of the cube campaign. Over the whole sphere transport and the ideal expression agree within 0.2\%. Averaged over the volume, the ideal response is $\bar F=3E_4(\tau)+(3\kappa_q/8)[1-2E_3(2\tau)]$: chords entering with a cosine distribution have length $2R\mu$, which turns the transmission into $3E_4(\tau)$, and $G$ averages to 3/2; direct integration of the radial profile reproduces this to $10^{-5}$. The volume mean therefore exceeds unity once $\kappa_q>8[1-3E_4(\tau)]/\{3[1-2E_3(2\tau)]\}$, which is 2.607 at $\tau=3$ and 8/3 for an opaque wall, whereas the centre requires $\kappa_q>4(1-e^{-\tau})/[1-2E_3(2\tau)]$, 3.803 at $\tau=3$. The response rises monotonically with radius whenever $\kappa_q[1-2E_3(2\tau)]/4>\tau e^{-\tau}$, which holds for every capture spectrum considered here, and grows without limit towards the wall. A sphere whose centre is protected therefore crosses the unshielded value at a single radius $x^{*}=\rho^{*}/R$, and its amplified fraction is $1-x^{*3}$; a sphere whose centre is amplified is amplified throughout. Supplementary Note~2 and Supplementary Tables~1 and 2 give the central response, volume mean, crossing radius and amplified fraction for the four gadolinium sources and for the five measured spectra. With Ferrari--Pelliccioni coefficients the transported sphere gives 0.79 in its central 2~cm and 1.12 over its volume; for the measured and FIFRELIN spectra, whose ideal volume means are then 0.99, the amplified fraction falls to 35\%. Under ICRU 95 the whole volume is amplified. For a complete, uniform sphere in a spatially uniform field, the response at the centre and its average over any concentric shell or ball depend only on the scalar fluence and its spectrum, whatever the angular distribution, because every direction of incidence gives the same such averages; the pointwise radial profile and the amplified fraction assume isotropic illumination, and none of this extends to partly covered spheres.

\subsect{Partial coverage}
Patches covering a fraction $f$ of a sphere receive the external inward current with a cosine distribution and absorb with probability $a(\mu)=1-e^{-\tau/\mu}$. A neutron entering at one surface point with a cosine-distributed direction leaves at a point distributed uniformly over the surface, independently of the entry point, and meets the wall at both ends with the same cosine\cite{jacquez1955}. With $c$ and $c'$ the coverage (0 or 1) at entry and exit, the captures per incident neutron are $C=2fP_1(\tau)-\langle c\,c'a^{2}\rangle$, and at the centre the response is $(1-f)+fe^{-\tau}+\kappa C/4$. For opaque patches $\langle c\,c'\rangle=f^{2}$, which gives Eq.~(\ref{eq:coverage}) for any arrangement. At finite $\tau$ the cross term depends on the arrangement, but it has lower and upper bounds that hold for every arrangement and are exact for the complete sphere (Supplementary Note~3); direct sampling of a polar cap and of 144 randomly selected cells at $f=0.25$, 0.5, 0.75 and 0.9 gave values inside them in every case. Because every point of a spherical wall has the same volume-integrated photon kernel, the volume mean also depends on the arrangement only through $C$, and the same bounds show that a partial covering never does better on average than in proportion to its coverage (Supplementary Note~3). For the quarter-covered sphere at $\tau=3$ under ICRP 74 coefficients, the bounds give central responses of 1.077--1.082 (measured spectrum) and 1.105--1.110 (native) and volume means of 1.228--1.235 and 1.270--1.277. The complete sphere protects its centre and the quarter-covered sphere amplifies it, for every arrangement, whenever $2.217<\kappa_{74}<3.803$. The measured gadolinium value, 2.938, stays inside this window for a uniform $\pm15\%$ scaling of its photon response, and so does the value before normalization, 3.161; across these cases the largest complete-shell central response is 0.958 and the smallest partial-shell central response 1.030 (Extended Data Fig.~2 and Supplementary Tables~3 and 4). This is a source-response sensitivity test, not a confidence interval. In the opaque limit a quarter-covered sphere captures a quarter of the incident neutrons on first encounter and three sixteenths after they cross the cavity through the openings, so 3/7 of its captures are fed through the openings. None of the partial-coverage results has been transported; they are predictions of the ideal model.

\subsect{Measured capture spectra}
Table~10.1 of Harper's thesis\cite{harper1969} gives line plus unresolved-continuum intensities in 250~keV bins up to 8~MeV for natural neodymium, samarium, europium, gadolinium and erbium, from Ge(Li) pair-spectrometer and Compton-suppression measurements at the MIT reactor; we transcribed it from the scanned thesis. Harper normalized each spectrum by dividing every bin by the observed fraction of the binding energy (Table~F-1 of the thesis: 91.0, 86.4, 86.3, 107.6 and 99.2\%), so multiplying back by that fraction recovers the values before normalization, and he estimated a 15\% relative standard deviation for the intensities of strong lines and for the observed fraction. With photons at the bin mid-points, and the 182 and 184~keV lines of gadolinium and erbium at their energies, the transcribed spectra reproduce the capture binding energy within 1.0\%, erbium being referred to the binding energy used in Harper's analysis (Supplementary Note~5). Photons below the 200~keV analysis threshold, other than these two lines, are absent; in the FIFRELIN cascade the 10--200~keV band carries 1.4--1.7\% of $\Gamma$. The folds give $\Gamma=28.56$, 32.39, 23.81, 31.15 and 29.91~pSv~cm$^{2}$ (ICRP 74), 24.17, 29.42, 21.13, 27.44 and 26.26 (Ferrari--Pelliccioni) and 24.71, 28.10, 20.78, 27.12 and 26.00 (ICRU 95) for Nd, Sm, Eu, Gd and Er; averaging the coefficients over each bin instead changes $\kappa$ by less than 0.3\%. The measured spectra test the threshold classification; they do not measure an enclosure response.

\subsect{Sensitivity of the classification}
Lowering $\kappa_{95}$ to four would require a reduction of 28\% for dysprosium, 30\% for europium, 41\% for hafnium and 45--49\% for gadolinium, samarium and cadmium. These are margins, not uncertainties. Where independent spectra exist they lower $\kappa_{95}$ by 4--9\%. The resolved capture lines of cadmium, dysprosium and hafnium carry only 31, 29 and 22\% of the capture energy\cite{rasmussen1969}, so line catalogues cannot test their native spectra; resolved lines from the Evaluated Gamma-ray Activation File\cite{firestone2006} for $^{114}$Cd, $^{150}$Sm, $^{152}$Eu, $^{165}$Dy and $^{178}$Hf give partial $\kappa_{95}$ of 0.21--2.13 and neither confirm nor exclude the native values (Supplementary Note~5). Full-cascade measurements such as those for $^{113}$Cd at its 0.178~eV resonance\cite{rusev2013} would test them directly.

\subsect{Gadolinium cascade models}
The conversion-aware source was the public FIFRELIN release\cite{almazan2023,almazan2022z}. Ten fixed byte windows of the daughter-isotope files gave 52,246 complete cascades for $^{156}$Gd and 53,898 for $^{158}$Gd, weighted to the natural capture fractions of 0.18483 and 0.81517; the windows and checksums are given in Supplementary Data~1. Including pair rest-mass energy, every event closes the available energy to within 0.15~keV (Supplementary Note~5). FIFRELIN lowers the photon response per capture by 8.5, 12.1 and 8.2\% for the ICRP 74, Ferrari--Pelliccioni and ICRU 95 coefficients, giving $\kappa_{95}=6.73$; only 18\% of the ICRU 95 decrease comes from the 10--200~keV band, the rest from response moving from the 0.2--3~MeV band to the 3--10~MeV band (Extended Data Fig.~5). The ANNRI-Gd generator, built from germanium-spectrometer measurements of thermal capture on gadolinium at J-PARC with nuclear-model inputs for the unresolved cascade\cite{hagiwara2019,tanaka2020}, was sampled 2.2 million times. It emits photons only and gives $\Gamma=32.48$, 29.50 and 28.14~pSv~cm$^{2}$ ($\kappa=3.06$, 2.78 and 7.02), 4--5\% below the native values; it was not used in the Klykov reconstruction.

\subsect{Reconstruction of the Klykov experiment}
The reconstruction takes from the publication\cite{klykov2001} the gadolinium concentration (6.63~mg~cm$^{-3}$ of natural gadolinium), the comparison of loaded and blank Fricke solutions in a reactor beam and the reported increment. The remaining geometry, three cylindrical solution volumes in quartz in a transverse thermal beam, is a reconstruction choice guided by the publication (Supplementary Note~6). The calculation used pointwise JEFF-3.3 gadolinium data at 296~K and thermal scattering for hydrogen in water, and recorded 262,060 captures with positions, isotopes and weights. For the two dominant isotopes, which carry 99.993\% of the weighted captures, the native secondaries were replayed and then replaced by sampled FIFRELIN photons, electrons and positrons emitted isotropically, which preserves the mean deposited energy but not event-wise angular correlations. The corrected increment, the additional energy deposited locally per capture, is the native neutron increment minus the native replay plus the FIFRELIN replay, so the capture products are replaced rather than added; no factor was fitted to the measurement. The FIFRELIN photons deposit 12.4~keV less than the native photons, and electrons and positrons add 59.1~keV. The modelled loaded-to-blank neutron fluence ratio is 0.636, against about 0.754 implied by the published table, so the beam normalization and the low-energy chemical yield remain systematic limitations (Supplementary Note~6).

\subsect{Thermal Maxwellian field}
For a 293~K Maxwellian fluence spectrum with $\tau=3\,(E_0/E)^{1/2}$, $E_0=25.3$~meV, and the tabulated neutron coefficients, the spectrum-weighted form of Eq.~(\ref{eq:bound}) amplifies at every interior point if $\Gamma$ exceeds 16.4~pSv~cm$^{2}$ under ICRU 95 or 41.9~pSv~cm$^{2}$ under \Hten, assuming a capture spectrum independent of neutron energy; 99\% of the fluence lies below 0.168~eV. This is a sufficient bound. Separately, the exact response at the centre of an ideal complete sphere, the Maxwellian average of $e^{-\tau}h_n+(\Gamma/4)[1-2E_3(2\tau)]$ divided by that of $h_n$, is 0.64--0.91 under \Hten\ and 1.29--1.87 under ICRU 95 for all native and measured spectra (Supplementary Note~7). Resonance capture is not tested.

\subsect{ICRP 116 isotropic weighting}
For Extended Data Fig.~4 the archived track-length spectra of the cube campaign were folded with the ICRP 116 effective-dose-per-fluence coefficients for isotropic (ISO) irradiation\cite{icrp116}, used only as fluence weights. Neutron values were taken from Table A.5 between $10^{-9}$ and $5\times10^{-6}$~MeV (1.76~pSv~cm$^{2}$ at $2.5\times10^{-8}$~MeV, 1.763~pSv~cm$^{2}$ at 25.3~meV by log--log interpolation), and photon values from Table A.1 as corrected in the ICRP 116 corrigenda published with Publication 129; all 31 photon entries used agree with the corrected table. The folded whole-cavity responses agree with FLUKA's built-in EDISO estimator, scored independently in the same runs, within 0.05\% in every region; the coefficients and both estimates are given in the Source Data. The result is an ISO-weighted fluence response in an empty cavity, not an effective dose to a person.

\subsect{Design rules and a proposed measurement}
The liner fractions hold the transported neutron response of the whole cube fixed and give the fraction of the capture-photon response that must be removed to return the cavity to its unshielded response (31.2, 31.3 and 34.3\% for gadolinium, samarium and cadmium with ICRP 74 coefficients; 70.0, 70.1 and 71.3\% under ICRU 95); they are fractions of a response, not liner thicknesses (Source Data). For a hollow sphere of 10~cm radius lined with natural gadolinium foil about 25~$\mu$m thick ($\tau\approx3.8$), the ideal photon response averaged over a central sphere of 2~cm radius is 6.8--7.4~pSv~cm$^{2}$ under ICRU 95 and 7.8--8.5~pSv~cm$^{2}$ under \Hten\ with ICRP 74 coefficients per unit external thermal fluence, across the four gadolinium spectra. Paired $^{6}$LiF and $^{7}$LiF thermoluminescent dosemeters, or a gadolinium-free ionization chamber behind a $^{6}$Li shield, could separate the photon and neutron components if the detector response and the shielding of the instrument are included; because the central and volume-averaged responses of a complete sphere do not depend on the angular distribution, a broad uniform beam suffices.

\subsect{Statistics}
Transport means and standard errors use the five independent production cycles, with the uncertainty of the air reference propagated in ratios. For source-normalized quantities a delete-one-cycle jackknife removed source and receiver contributions together, preserving their covariance. The Klykov replay used five independent blocks. Quoted errors describe Monte Carlo sampling only; nuclear-model, material and coefficient uncertainties are discussed in the text and are not assigned probability distributions.

\subsect{Use of generative artificial intelligence}
The author conceived the study. ChatGPT (OpenAI) and Claude (Anthropic) assisted with analytical exploration, code development, analysis, plotting, drafting and language editing. The author verified the results and takes responsibility for the final manuscript.

\sect{Data availability}
Source data are provided with this paper. The Source Data file contains the values underlying all figures and tables, including the full set of transported responses and the transcribed measured spectra; Supplementary Data~1 contains the machine-readable plotting inputs and analytic arrays. The transport input decks, scoring outputs and capture-event inventories of the cube, sphere and Klykov calculations, and the FIFRELIN cascade windows used here, are deposited in Zenodo at https://doi.org/10.5281/zenodo.25234438 (ref.~\citenum{maghrbi2026zenodo}); during review the files are available to the editors and referees through a private link, and they will be made public on publication. The public FIFRELIN cascade release is available at \url{https://doi.org/10.5281/zenodo.6861341}.

\sect{Code availability}
The geometry integrators, reduction scripts, figure scripts and transport input files are provided in Supplementary Software~1 and are also deposited with the data in Zenodo (https://doi.org/10.5281/zenodo.25234438), with instructions that distinguish figure reproduction from a fresh transport calculation. FLUKA is distributed by its developers under its own licence and is not redistributed.

\sect{References}
\renewcommand{\refname}{}

\sect{Acknowledgements}
The author thanks the developers of FLUKA, of FIFRELIN and of the ANNRI-Gd generator for making their codes and data publicly available.

\sect{Author contributions}
Y.M. conceived the study, performed the calculations and analysis, and wrote the manuscript.

\sect{Competing interests}
The author declares no competing interests.

\sect{Additional information}
Supplementary Information is available for this paper. Correspondence and requests for materials should be addressed to Y.M.

\clearpage
\setcounter{figure}{0}
\renewcommand{\figurename}{Extended Data Fig.}
\begin{figure}[!tbp]
\centering
\includegraphics[width=\linewidth,height=0.6\textheight,keepaspectratio]{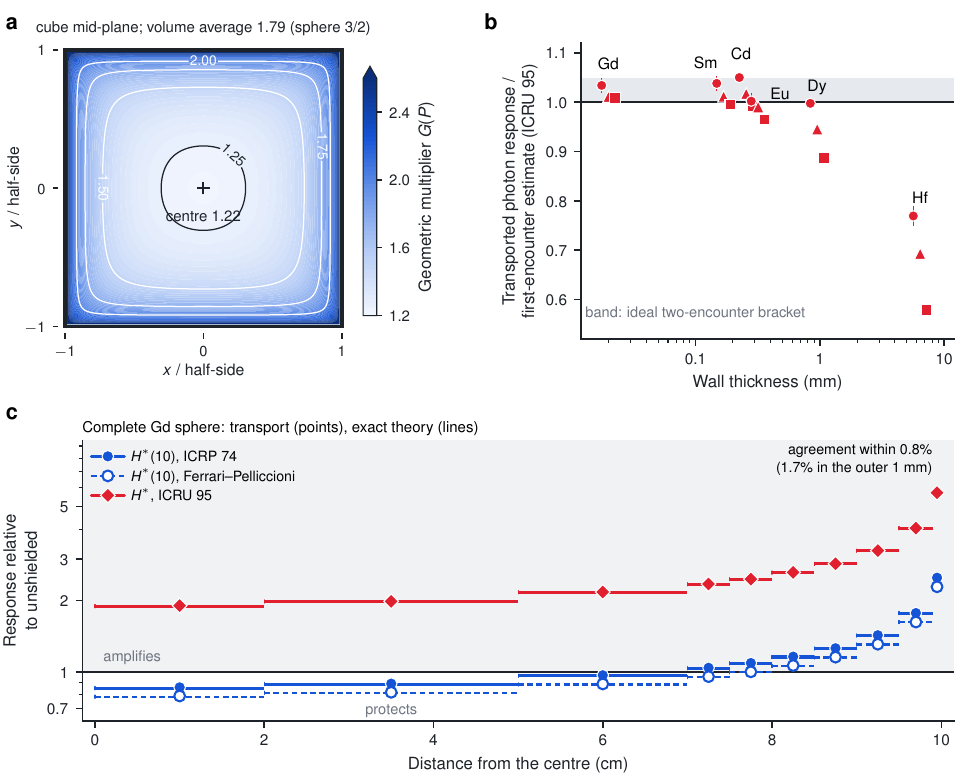}
\caption{\textbf{Geometry and transport details.} \textbf{a} $G$ on the mid-plane of the cube (black frame), from exact face integrals, with contours at 1.25, 1.5, 1.75 and 2.0; coordinates in units of the half-side. The volume average is 1.79, against 3/2 for a sphere. \textbf{b} Transported photon response divided by the first-encounter estimate $\kappa_qP_1\bar G/4$, for ICRU 95 coefficients, against wall thickness, for the central 2~cm cube (circles), the inner 16~cm cube (triangles) and the whole cavity (squares); the grey band is the ideal two-encounter bracket, from 1 to $1+e^{-3}$. \textbf{c} Complete gadolinium-lined sphere of radius 10~cm at $\tau=3$ for the three coefficient sets: transported responses in ten concentric shells at the shell mid-radii (points) and the exact ideal-sphere response averaged over each shell (lines), computed from geometry and the native gadolinium $\kappa_q$ without fitted parameters. Error bars are standard errors from five transport cycles.}
\end{figure}
\begin{figure}[!tbp]
\centering
\includegraphics[width=\linewidth,height=0.55\textheight,keepaspectratio]{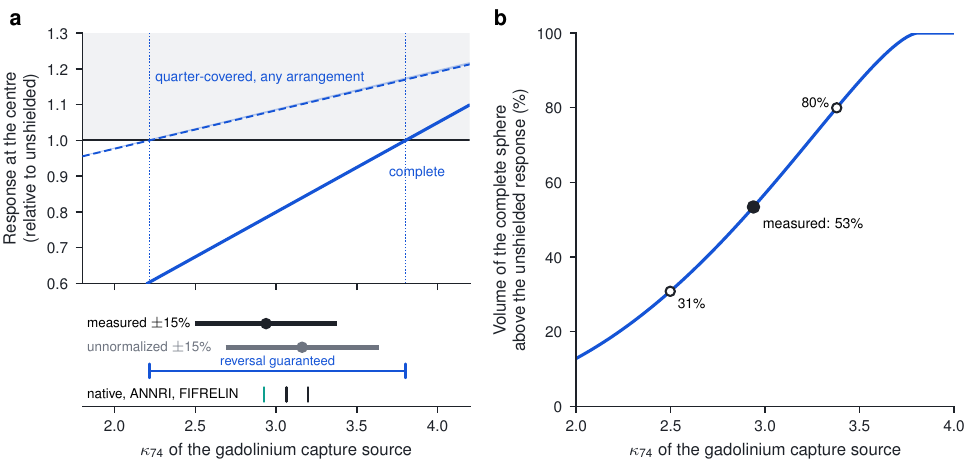}
\caption{\textbf{Source-response sensitivity of the spherical predictions} (\Hten, ICRP 74 coefficients, $\tau=3$). \textbf{a} Central response of the complete sphere (line) and of the quarter-covered sphere (band, bounds valid for any arrangement of the remaining wall; dashed, lower bound) against the capture response ratio of the gadolinium source. Dotted lines bound the window $2.217<\kappa_{74}<3.803$ in which the complete sphere protects its centre and the quarter-covered sphere amplifies it for every arrangement. Below, the measured value, 2.938, with a uniform $\pm15\%$ scaling of its photon response; the same for the spectrum before Harper's energy normalization (3.161); and the native, ANNRI-Gd and FIFRELIN values. \textbf{b} Fraction of the volume of the complete sphere in which the response exceeds the unshielded value (isotropic illumination), against $\kappa_{74}$; points mark the measured spectrum and its $\pm15\%$ scalings. This is a sensitivity test, not a confidence interval.}
\end{figure}
\begin{figure}[!tbp]
\centering
\includegraphics[width=\linewidth,height=0.55\textheight,keepaspectratio]{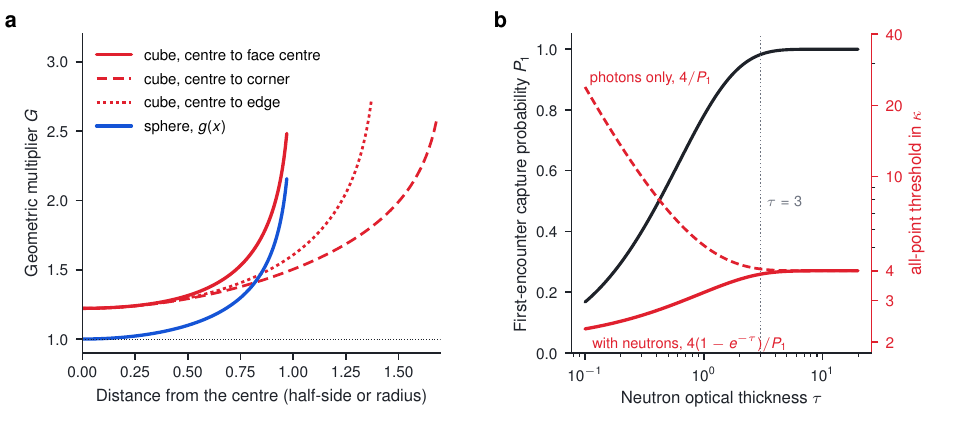}
\caption{\textbf{Geometric multiplier and first-encounter capture.} \textbf{a} $G$ along three lines from the centre of a cube (to a face centre, an edge and a corner), from exact face integrals, and $g(x)$ for a sphere; distances in units of the half-side or radius. \textbf{b} First-encounter capture probability $P_1(\tau)$ (left axis) and the all-point threshold in $\kappa$ (right axis), with the neutron term (solid, $4(1-e^{-\tau})/P_1$) and with photons alone (dashed, $4/P_1$). At $\tau=3$ (dotted line) the two thresholds are 3.87 and 4.07.}
\end{figure}
\begin{figure}[!tbp]
\centering
\includegraphics[width=\linewidth,height=0.5\textheight,keepaspectratio]{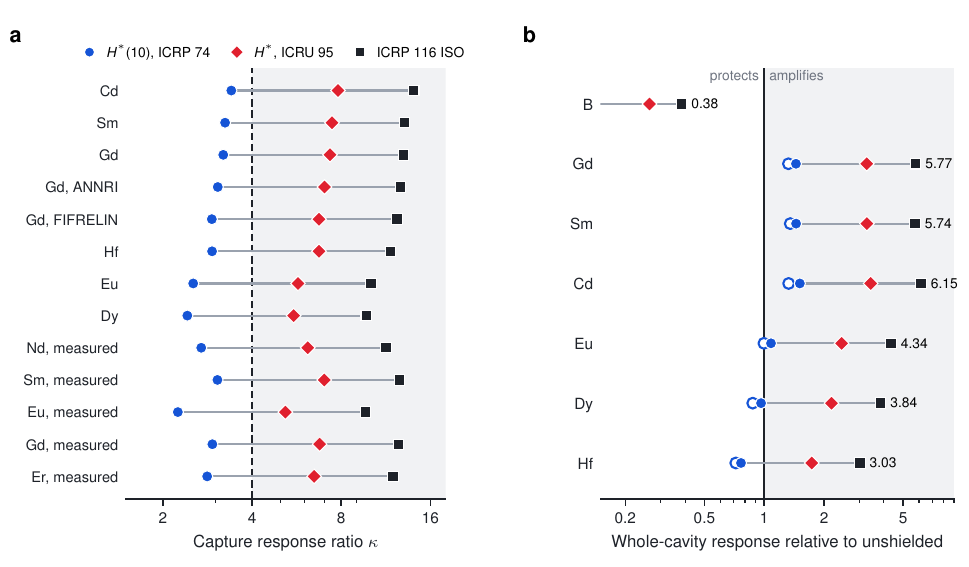}
\caption{\textbf{ICRP 116 isotropic weighting.} \textbf{a} Capture response ratios of the native, model and measured capture spectra for \Hten\ with ICRP 74 coefficients (circles), for ICRU 95 \Hst\ (diamonds) and for the ICRP 116 effective-dose-per-fluence coefficients for isotropic irradiation used as fluence weights (squares). The dashed line marks $\kappa=4$. \textbf{b} Whole-cavity response of the seven walls of Fig.~\ref{fig:paradox} relative to the unshielded cavity under the four weightings (open circles, Ferrari--Pelliccioni); numbers give the ISO-weighted values. Photon coefficients are from the corrected ICRP 116 Table A.1; the folds agree with FLUKA's built-in EDISO score within 0.05\%. These are fluence responses in an empty cavity, not doses to a person.}
\end{figure}
\begin{figure}[!tbp]
\centering
\includegraphics[width=\linewidth,height=0.3\textheight,keepaspectratio]{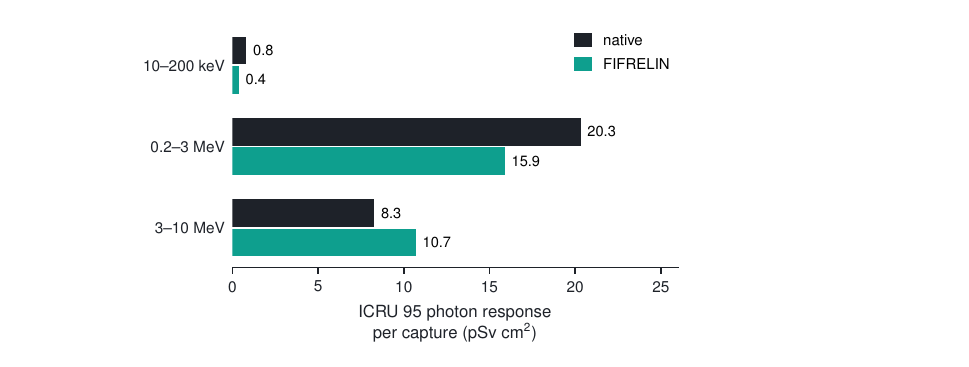}
\caption{\textbf{Photon response of the gadolinium capture source by energy band.} ICRU 95 photon response per natural-gadolinium capture from the native FLUKA source and the FIFRELIN cascade in three photon-energy bands, with the isotope weighting of Fig.~\ref{fig:source}b.}
\end{figure}
\begin{figure}[!tbp]
\centering
\includegraphics[width=\linewidth,height=0.4\textheight,keepaspectratio]{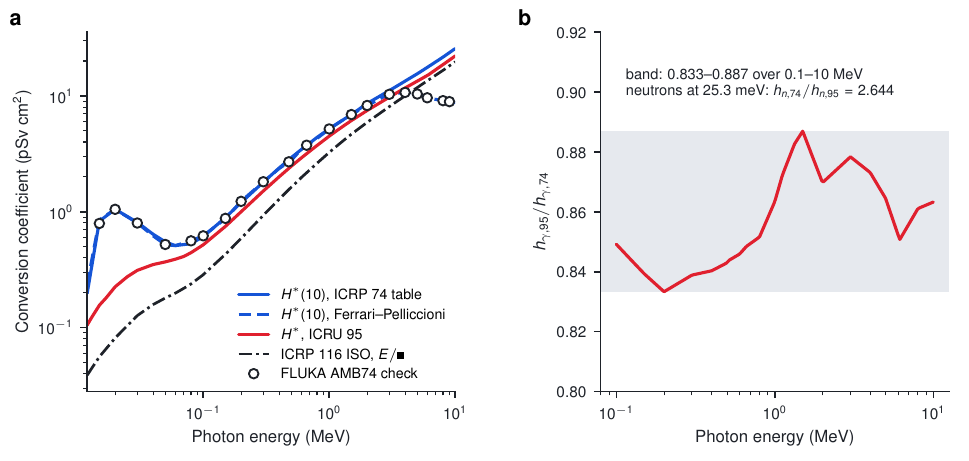}
\caption{\textbf{Photon conversion coefficients.} \textbf{a} Fluence-to-response coefficients for \Hten\ (ICRP 74 table and Ferrari--Pelliccioni) and for ICRU 95 \Hst, the ICRP 116 effective dose per fluence for isotropic irradiation for comparison, and FLUKA AMB74 monoenergetic checks (open circles). \textbf{b} Ratio of the ICRU 95 and ICRP 74 photon coefficients; the grey band marks its range over 0.1--10~MeV.}
\end{figure}
\begin{figure}[!tbp]
\centering
\includegraphics[width=\linewidth,height=0.55\textheight,keepaspectratio]{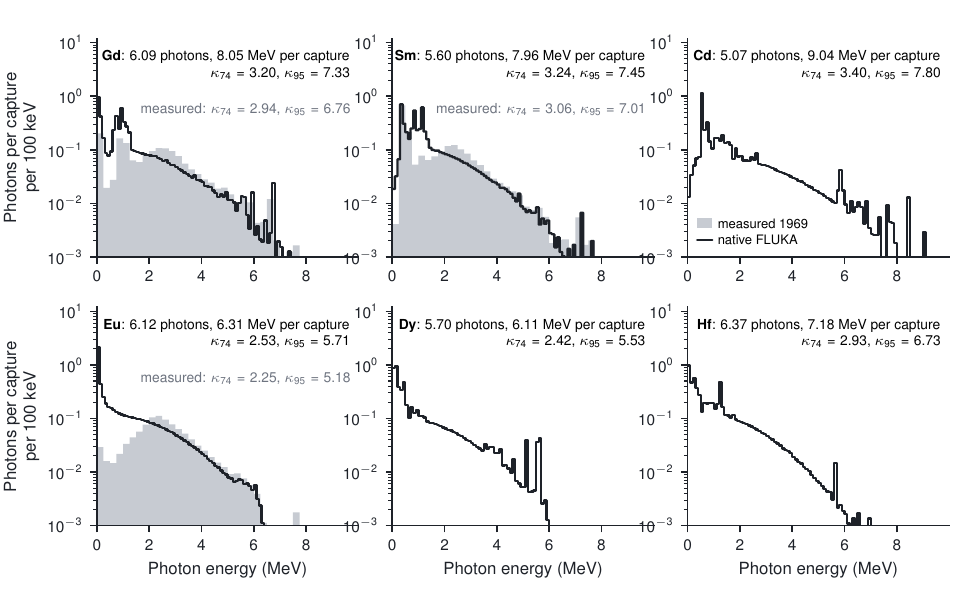}
\caption{\textbf{Native capture photon spectra} of the six radiative absorbers per natural-element capture, in 100~keV bins, with photon multiplicity, mean total photon energy and $\kappa$ under \Hten\ (ICRP 74) and ICRU 95. Grey: measured line-and-continuum spectra of samarium, europium and gadolinium\cite{harper1969}, given in 250~keV bins and rescaled to 100~keV.}
\end{figure}
\end{document}